# A New Assessment of Undergraduates’ Use and Integrity Perceptions of AI for Homework: A Cross-National Validation of Paired Scales

Turhan K. Carroll[a*], Yossi Ben-Zion[b], David Perl-Nussbaum[c], Colin G. West[c], Noah D. Finkelstein[c]

[a] Department of Workforce Education and Instructional Technology, University of Georgia, Athens, Georgia, 30602, United States

[b] Department of Physics, Bar-Ilan University, Ramat Gan 52900, Israel

[c] Department of Physics, University of Colorado Boulder, Boulder, Colorado 80309, United States

[*] Corresponding Author: Turhan K. Carroll

Email: tkcarroll@uga.edu

ORCID: 0000-0002-0527-9544

## Abstract

Generative AI use has proliferated its adoption among undergraduate students taking physics courses at a rate that has outpaced changes in instructional strategies and academic policies. Students often use AI in a variety of ways even when they believe some of these uses violate academic integrity. While recent research has explored AI use among undergraduates or has explored students’ perceptions of AI use, few studies have explored AI use and integrity perceptions together. We report the development and validation of a dual-response instrument that allows for examination of students’ AI use frequency and their integrity perceptions of such uses for completing physics homework. The scales were validated on undergraduate students in the United States ($N = 272$) and Israel ($N = 190$). After establishing scalar measurement invariance of each scale we performed latent means comparisons of AI use frequency and integrity perceptions for students in each country. Our study resulted in two scales, each having a second-order factor structure: the FAI scale which assesses AI use frequency for various homework tasks; and the IAI scale which assesses students’ integrity perception of each of the AI uses. We found that Israeli students use AI more often ($\Delta\kappa = -1.177$, $p < .001$, $d = -1.02$), but US students view AI use as a more serious violation of academic integrity ($\Delta\kappa = 1.213$, $p < .001$, $d = .89$). We discuss the implications of these findings, recommendations for instructors who desire to use these scales, and limitations and future research directions for development of these scales.

# 1. Introduction

Since the release of ChatGPT in late 2022, student use of Generative AI has risen quickly. Early large surveys found that about two thirds of students were using AI tools (Chirikov et al., 2026; Guo et al., 2025; Ravšelj et al., 2025; von Garrel & Mayer, 2023), whereas more recent figures are around 90%, with use especially common in STEM fields (AI in Higher Education Global Survey 2026, 2026; Stephenson & Armstrong, 2026; von Garrel & Mayer, 2023). With use now close to universal, Generative AI is an integral part of STEM undergraduate learning, and we need tools to better understand how students use AI tools, how they judge those uses, and how it affects their learning.

Especially important is understanding students’ AI use patterns during homework in STEM disciplines where homework is often a vital component of student learning. Homework is where students practice problem solving and it is largely unsupervised, so AI use there is least visible to instructors, and yet, may matter most for learning. AI use during homework is known to be high (Stephenson & Armstrong, 2026), but we need tools that offer more nuance and probe specific kinds of use. For example, a student can ask AI to clarify a homework question, give them a hint, or to produce a complete solution, and these uses are unlikely to have the same consequences for learning.

Research on help-seeking has framed it as a problem solving skill, and has separated help that is instrumental to students’ own work from help that replaces it (Nelson-Le Gall, 1981). This distinction appears to carry over to AI, as studies show that students with mastery goals were associated with instrumental help seeking (Sung & Thomas, 2025) or that high performers used AI for inquiry and exploration rather than task delegation (Rinja et al., 2026). How students use AI is also tied to what they consider to be acceptable forms of use. Students draw the line between legitimate and illegitimate use a the level of the task for which AI is used, rather than treating AI as a single prohibited tool (Chen et al., 2026; Lee et al., 2024), and these judgments are related to how often they use it (Ortiz-Bonnin & Blahopoulou, 2025).

Existing measures of students’ AI use leave a few gaps. First, there are few validated measures of specific AI uses in STEM problem solving. Existing instruments ask how often students use AI for general academic tasks such as exam preparation or homework, rather than what students ask AI to do within a task (Stojanov et al., 2024). Asking at that specific level requires a discipline-specific instrument, since both the tasks and the ways students use AI differ across disciplines (Chirikov et al., 2026). Second, frequency of use and integrity perceptions are typically measured separately, making it hard to compare what students consider acceptable with what they actually do. Third, comparisons across countries typically do not test whether an instrument measures the same thing in each group. Integrity perceptions are conceptualized as being based on norms that form in particular local cultural and institutional contexts and peer groups (McCabe & Trevino, 1993). This makes cross-national comparisons worth-while; however, existing cross-national studies of AI use compare scores without first establishing measurement invariance of the instruments used in these studies (Agyare et al., 2025). Without evidence of measurement invariance, it is difficult to clearly distinguish between whether reported results reflect cultural differences in AI use or whether they reflect differences in how students in each group read the items or use the response scale (Harrington et al., 2025; Vandenberg & Lance, 2000).

To address these gaps, we developed a dual-use instrument in which students rate a set of specific AI uses twice: for how often they use AI in that way (Frequency of AI Use scale, FAI), and for how serious a violation of academic integrity they consider it (Integrity Perceptions of AI Use scale, IAI). Both scales are built on the same set of AI uses, drawn from students’ own descriptions of how they use AI during their physics homework. Because the same uses are rated on both scales, the instrument provides insight to how often students use AI and their perceptions of the integrity of these uses, and whether students group the uses the same way when they do them as when they judge them. We tested the instrument with undergraduate students in physics classes in Israel and the United States, in Hebrew and English respectively. A scale validated in two languages and in two institutional settings is more useful than one validated on a single campus, and the comparison provides a direct test of whether the instrument can detect differences between groups once measurement invariance has been established.

This paper makes four contributions to the literature on AI use among undergraduate students in STEM classes. First, it provides psychometric validation of the two scales that constitute the dual-use instrument. We present evidence for their factor structure (found through exploratory factor analysis on one sample and confirmed on an independent second sample). Second, we show that the AI uses do not group the same way on the two scales. Third we establish measurement invariance across the Israeli and US samples. Fourth we compare latent means across the two samples and show that the instrument detects large, interpretable differences between them.

# 2. Literature Review

## 2.1 Help-Seeking: Instrumental Versus Executive Help

Help-seeking theory offers a useful lens for understanding how students use AI while solving problems. Nelson-Le Gall (1981) framed help-seeking as a problem-solving skill from the learner’s perspective. She distinguished instrumental help-seeking, in which learners seek only the help they need to solve the problem themselves, from passive dependency, in which learners seek help to avoid the work altogether. Her heuristic model of the help-seeking process ends with the learner evaluating the help received. Karabenick & Berger (2013) later positioned help-seeking as a self-regulated learning strategy and described the personal and situational factors that keep learners from seeking help when it is needed, among them the perceived social cost of asking. AI tools remove much of that cost. They are available at any hour and require no one to ask a person for anything. However, it is this easy access that may promote passive dependency among learners.

Recent work on AI suggests the concern is warranted, and these studies generally refer to passive dependency as executive help-seeking. Among undergraduates, mastery-approach goals were positively related to instrumental help-seeking and negatively related to executive help-seeking from ChatGPT (Sung & Thomas, 2025). Compared with learners who sought help from human experts, learners using AI asked more operational questions and often skipped evaluating the help they received (A. Chen et al., 2025), which is the final stage in Nelson-Le Gall’s model. In programming, high performers used AI for inquiry and exploration, while low performers delegated tasks and asked for ready-made solutions (Rinja et al., 2026). In physics, students in online introductory courses a year after ChatGPT’s release still relied mostly on traditional internet resources, and their help-seeking fell into distinct patterns (Kortemeyer & Bauer, 2024). Help-seeking from AI has also been examined among middle school students solving physics problems in a game-based setting (C.-H. Chen & Law, 2025). Among university physics students, most used ChatGPT pragmatically for scaffolding tasks such as conceptual clarification and finding starting points for problem-set questions, while a minority avoided it over concerns about overreliance (Becker et al., 2026).

What this literature largely leaves aside is the purpose behind each use and how students judge its integrity. Stojanov et al. (2024) documented how much students rely on ChatGPT across general academic tasks but did not ask whether students considered those uses acceptable. For this reason, the two instruments examined in this study ask students about the same set of AI uses in solving physics homework, one asking how often they use AI for each task and the other how serious a violation of academic integrity they consider each one. The uses range from help that supports a student’s own reasoning, such as receiving explanations of the physics concepts needed for the solution, to help that replaces it, such as requesting a complete solution by pasting in the full question, so the data can show whether students themselves draw this distinction.

## 2.2 Cognitive Offloading and Learning

Where help-seeking theory concerns why students turn to AI, research on cognitive offloading concerns what happens to learning once they do. Risko & Gilbert (2016) defined cognitive offloading as using physical action to change the information-processing requirements of a task and so reduce its cognitive demand, as when someone sets a digital reminder instead of remembering an appointment. In their framework, the decision to offload depends on the demands of the task and on learners’ metacognitive evaluations of their own abilities. These evaluations are often inaccurate, and people sometimes offload when it gives them no benefit at all. Offloading also has costs. It lightens the load on working memory, but it can weaken memory for what was offloaded and, over time, erode the skills involved.

Generative AI widens what can be offloaded. In a writing task, learners using ChatGPT improved their essays more than learners supported by a human expert, by writing analytics, or by nothing, yet their knowledge gain and transfer were no different (Fan et al., 2025). The authors described this as “metacognitive laziness,” a pattern suggesting that learners may hand off planning and monitoring along with the work itself. High school students who practiced mathematics with GPT-4 performed better during practice but worse once access was removed (Bastani et al., 2025). Among AI users more broadly, greater trust in AI was associated with delegating more cognitive tasks to it, and heavier offloading with lower critical thinking, which the author concluded creates a dependence on AI for routine cognitive tasks (Gerlich, 2025). In physics, offloading procedural steps or visualizations to ChatGPT improved students’ performance, but it supported understanding only when students actively monitored the output (Mirza & Rebello, 2025). Without that monitoring, physics students often failed to recognize incorrect ChatGPT answers and relied largely on copying and pasting, wrongly assuming nearly half of the solutions they produced with its support to be correct (Krupp et al., 2024).

The two frameworks describe the same choice from different sides. Help-seeking theory asks what the learner wants from the help; offloading research asks which part of the cognitive work is handed off. Instrumental help resembles offloading the routine parts of a task while keeping the reasoning, and executive help resembles offloading the reasoning itself. Read this way, the cost of offloading appears to depend less on whether students offload than on what they offload. The AI uses in both instruments also vary in which part of a physics problem is delegated, from receiving an explanation of the final result to getting help with technical mathematical steps or creating graphs and visualizations. Neither framework indicates whether students themselves treat routine procedural help as a distinct kind of use, so this study examines empirically how their responses to these uses group.

## 2.3 Academic Integrity as a Perception

Whether a given use of AI helps or harms learning is a separate question from whether students consider it acceptable. McCabe & Trevino (1993) moved the study of academic dishonesty away from individual traits and toward social context. Students’ perceptions of their peers’ behavior were the strongest predictor of self-reported cheating, and honor codes appeared to work when they made integrity a responsibility shared among students rather than a rule handed down to them. In other words, integrity tends to be defined horizontally, through what peers do and accept, more than vertically through written policy. Physics has its own example. In an introductory physics course, homework copying was associated with lower learning (D. J. Palazzo et al., 2010), and over half of college students regarded such copying as trivial or not cheating at all (Palazzo, 2006).

With AI, those peer norms are still forming. Cheating rates among U.S. high school students stayed roughly stable after ChatGPT’s release, and students separated acceptable uses, such as brainstorming, from unacceptable ones, such as generating a full essay (Lee et al., 2024). A year and a half later, students were still drawing these boundaries task by task rather than treating AI as a single prohibited tool (R. Chen et al., 2026). In online introductory physics courses, 29% of students reported at least some AI use during exams where it was prohibited (Kortemeyer & Bauer, 2024). Teachers and students judged AI use by the same criterion, who does the cognitive lift, yet often disagreed about where a particular use fell (Mah et al., 2024). Among Irish university students, views shifted as students progressed through their studies (Morari et al., 2026). These perceptions also appear tied to behavior. Spanish undergraduates’ perceptions of academic dishonesty shaped how they weighed the risks of ChatGPT, which in turn related to how often they used it (Ortiz-Bonnin & Blahopoulou, 2025). Cotton et al. (2024) argue that because AI produces novel text that escapes traditional definitions of plagiarism, written rules alone cannot settle the boundary.

If integrity were simply a matter of following a rule, students’ judgments of a given AI use would be largely uniform. The evidence instead points to judgments that vary by task, by person, and by context, which makes them better treated as a perception that can be measured than as a fixed standard. Accordingly, the second instrument asks students to rate how serious a violation of academic integrity each use represents, rather than whether it is permitted, and treats those ratings as indicators of underlying integrity judgments. Because the uses range from those in which the student does the cognitive lift to those in which AI does it, the ratings can show whether students’ judgments follow that distinction.

## 2.4 Cultural Context and Measurement Invariance

National context adds another nuance. Integrity norms form within institutions and peer groups, and these differ from one country to the next. Comparisons of Israeli and U.S. students illustrate how. Peled et al. (2019) predicted on cultural grounds that Israeli students would report less academic dishonesty than U.S. students, yet the two groups reported the same level. Where they did differ was in their norms around peers: 57% of Israeli students said they would not report a peer’s misconduct, compared with 29% of U.S. students. Personality traits are also related to dishonesty differently in each country (Eshet et al., 2014). With AI, students in Canada and South Korea judged identical uses differently even though their institutions’ policies were functionally the same, and the authors cautioned that part of that difference may reflect how each group used the response scale rather than what students actually believed (Harrington et al., 2025). In order to ensure that national context was properly accounted for in our study, the survey was administered in Hebrew in Israel and in English in the United States, with translation being treated as a key step in building the instruments.

That caution points to a broader problem. A difference between countries, or the absence of one, can be interpreted only if the instrument measures the same construct in the same way in both groups. Establishing this measurement invariance is a logical prerequisite to any cross-group comparison (Vandenberg & Lance, 2000); when it does not hold, the construct may have a different structure or meaning in each group (Putnick & Bornstein, 2016). In order to ensure the validity of comparison of the survey scores between the two countries, we established measurement invariance for our instrument across the two samples.

## 2.5 Limitations of Existing Measures

Much of what is known about how students use AI comes from survey instruments developed for a single study. Many describe use in broad terms, asking whether or how often students use a tool such as ChatGPT, or for which general academic tasks, rather than what students ask the tool to do within a task (Stojanov et al., 2024). Others draw on technology acceptance models, which measure perceived usefulness and intention to use rather than the uses themselves (Bernabei et al., 2023). Integrity is measured less directly still. Studies typically ask students whether they have engaged in a list of cheating behaviors, or whether a given use is acceptable, and then report the percentage who agree (Lee et al., 2024).

These approaches work well for tracking prevalence, but they share three limitations. First, single items and yes/no responses cannot separate a student’s judgment from measurement error, and they treat each behavior as independent rather than as an indicator of a broader tendency. Second, few studies report evidence that their items form distinct, interpretable dimensions, such as factor analyses conducted on separate samples or reliability estimates for each dimension. Third, and most important for cross-national work, comparisons between groups assume that the items mean the same thing to every group. That assumption can be tested through measurement invariance (Putnick & Bornstein, 2016; Vandenberg & Lance, 2000), but in this literature it rarely is. Without such a test, a difference between countries could reflect a real difference in how students use or judge AI, or simply a difference in how they read the items.

The gap is sharper in physics. Physics education research on AI has focused mostly on how well AI performs on physics tasks (Kortemeyer, 2023; Polverini & Gregorcic, 2024), and survey work with physics students has measured acceptance of the technology or general use patterns rather than specific uses or integrity judgments (Agyare et al., 2025; Becker et al., 2026; Fouad & Bentley, 2026). The present study addresses these gaps by developing two companion instruments, one for the frequency of specific AI uses in physics problem solving and one for students’ integrity judgments of those same uses, examining their structure across independent samples, and testing whether they function equivalently for students in Israel and the United States.

## 2.6 The Present Study

The present study has two primary goals. First, to develop a dual-response instrument in which a single set of approaches to physics homework is rated twice: once for how frequently undergraduate students taking an undergraduate physics course in either the US or Israel use generative AI for various homework tasks and once for how severely students perceive that use as a violation of academic integrity. The next goal is to evaluate the instrument’s structure and cross-national comparability. To this end, four research questions are addressed.

*Research Question 1*: Are these students’ self-reported responses to items on frequency of AI use for tasks such as receiving hints, getting step-by-step guidance, or receiving help with calculations explained by an overarching Frequency of AI Use construct, and what first-order structure underlies it?

*Research Question 2*: Can these students’ ratings of the extent to which each of these items constitutes a violation of academic integrity be reduced to an overarching factor of AI Academic Integrity Perception, and if so, what first-order structure underlies it?

*Research Question 3*: Are the two scales measurement invariant across undergraduate students in Israel and the United States (e.g. are the item factor loadings and thresholds, second-order factor loadings, and the first-order factor intercepts equivalent across the two national contexts)?

*Research Question 4*: To what extent are the latent means for Frequency of AI Use and for AI Academic Integrity Perception different for Israeli and U.S. undergraduate students?

# 3. Methods

## 3.1 Instrument Development: Item Generation

Instrument development proceeded in two phases. The first phase employed an open-ended format to establish the domain of AI-assisted practices that undergraduates draw on when working physics homework problems. Because this behavioral domain had not previously been characterized empirically, a predetermined inventory of uses, whether derived from instructor intuition, from institutional policy language, or from survey instruments developed for earlier technologies, could not be assumed to provide adequate content coverage. The open-ended questions were therefore constructed so as not to presuppose the categories of use. The objective at this stage was descriptive domain coverage rather than measurement, and the range of practices was permitted to emerge from student reporting. The prompts presented no response options, examples, or candidate uses.

The phase one questionnaire comprised three open-response prompts, addressing generative AI tools, symbolic computation tools, and other digital resources. The AI-use item pool reported here was derived exclusively from the first prompt, “Detail in what ways students use ChatGPT/Claude/Gemini and similar tools in physics exercises.” Responses to the remaining two prompts were not used in scale development, and the characterization of use was left entirely to the respondent.

Two features of the prompt framing warrant note. First, the prompt was phrased in the third person (“in what ways students use…”), and the accompanying instructions stated that respondents were not required to disclose information about their own usage and asked them to include uses “generally done by students, not necessarily by you personally.” Second, respondents were explicitly invited to report “both legitimate uses and uses that you consider ethically problematic.” These design choices were intended to attenuate social-desirability pressure and to increase the probability that the elicited domain would capture uses that students themselves regard as illegitimate, which would otherwise be subject to systematic underreporting. Respondents were further informed that the questionnaire was anonymous and that "there are no right or wrong answers." No frequency or academic-integrity ratings were collected at this stage.

The open-ended questionnaire was administered at two institutions: Bar-Ilan University (Israel), in Hebrew, and the University of Colorado Boulder (United States), in English. The English questionnaire was a direct translation of the Hebrew original, with prompt wording, instructions, and framing held equivalent across the two versions. The questionnaire yielded $N = 104$ responses at Bar-Ilan and $N = 69$ at Boulder.

Responses were analyzed and inductively coded for recurring themes. Two researchers coded the full Hebrew corpus jointly, identifying recurring themes and consolidating closely related descriptions through consensus coding, with disagreements resolved by discussion until a single agreed-upon theme set was obtained. The resulting themes were then applied to the English instrument, in which the same uses were recovered, although with differing relative frequencies. Because the two sets of responses were collected independently, in two languages and from two student populations, we decided to develop a single instrument for use in both settings.

The theme set was subsequently reviewed by all authors, with the objectives of reducing ambiguity and of ensuring that each item described a use maximally distinguishable from the others. This review yielded a final set of 13 uses of AI in homework problem solving, which constituted the item pool for both response formats.

## 3.2 Participants

A total of $N = 560$ undergraduate physics students completed the instrument, 231 at Bar-Ilan University in Israel and 329 at the University of Colorado Boulder in the United States. Prior to analysis, 98 participants (41 from Israel and 57 from the United States) were removed because they had left more than half of the items blank on one or both surveys. This yielded an analytic sample of $N = 462$, comprising 190 participants from Israel and 272 from the United States.

Table 1 presents the demographic characteristics of the analytic sample by country. The two samples had a similar gender composition, with about 61% male participants in each. They differed in year of study and GPA: most U.S. participants were in their first year (58.8%), whereas the largest group of Israeli participants was in their second year (44.2%), and a larger share of U.S. than Israeli participants reported an A average (44.9% vs. 27.9%). Israeli participants were also older on average ($M = 21.9$, $SD = 3.6$, vs. $M = 19.8$, $SD = 2.7$).

**Table 1**

*Demographic Characteristics of the Analytic Sample, by Country*

| Characteristic | Total (N = 462) | Israel (n = 190) | United States (n = 272) |
| --- | --- | --- | --- |
| Age in years, M (SD) | 20.9 (3.4) | 21.9 (3.6) | 19.8 (2.7) |
| Age reported, n | 343 | 188 | 155 |
| Gender | | | |
| Male | 280 (60.6) | 115 (60.5) | 165 (60.7) |
| Female | 155 (33.5) | 69 (36.3) | 86 (31.6) |
| Non-binary | 4 (0.9) | 0 (0.0) | 4 (1.5) |
| Prefer not to say | 17 (3.7) | 4 (2.1) | 13 (4.8) |
| Not reported | 6 (1.3) | 2 (1.1) | 4 (1.5) |
| Year of study | | | |
| First year | 214 (46.3) | 54 (28.4) | 160 (58.8) |
| Second year | 152 (32.9) | 84 (44.2) | 68 (25.0) |
| Third year or higher | 85 (18.4) | 50 (26.3) | 35 (12.9) |
| Other | 7 (1.5) | 0 (0.0) | 7 (2.6) |
| Not reported | 4 (0.9) | 2 (1.1) | 2 (0.7) |
| GPA | | | |
| A (90–100) | 175 (37.9) | 53 (27.9) | 122 (44.9) |
| B (80–90) | 198 (42.9) | 78 (41.1) | 120 (44.1) |
| C or below | 73 (15.8) | 46 (24.2) | 27 (9.9) |
| Not reported | 16 (3.5) | 13 (6.8) | 3 (1.1) |

*Note.* Values are number (%) unless otherwise indicated; percentages use the column N. "Third year or higher" includes fourth-year and graduate students. GPA was harmonized across the two countries to a common scale.

The analytic sample was divided into two independent halves for calibration and cross-validation. A random number was assigned to each remaining participant, and participants were ordered by that number from smallest to largest within country. Exactly half of the Israeli participants and half of the United States participants were combined to form Sample 1 ($N = 231$; 95 from Israel and 136 from the United States), and the remaining halves from each country were combined to form Sample 2 ($N = 231$; 95 from Israel and 136 from the United States). Stratifying the split by country ensured that the two samples were matched on national composition.

## 3.3 Measures

### 3.3.1 Dual-Response Instrument

The 13 uses identified in the open-ended questionnaire phase were written as parallel item stems and administered in two embedded response formats, yielding two scales. The Frequency of AI Use (FAI) scale asks how often the respondent uses generative AI tools for each task. The Integrity Perceptions of AI Use (IAI) scale asks how severely the same behavior violates academic integrity. The two scales share an identical core mapping of 13 primary physics homework tasks, but they evaluate entirely independent latent psychological spaces: the FAI scale quantifies the behavioral frequency of how often undergraduates actively use generative AI tools, while the IAI scale evaluates the normative dimension of how severely those same students judge the moral implications of those behaviors. The final item set retained after scale refinement is listed with its factor assignments in Table 2. Item-level descriptive statistics for all 13 items of both scales are reported in Appendix A.

## 3.2 Analytic Strategy

The complete psychometric validation of the dual-response survey instrument was executed utilizing a parallel, multi-stage structural equation modeling pipeline across its two distinct embedded components: Frequency of AI Use (FAI) and Integrity Perception (IAI). The data analysis for both scales proceeded in parallel across four phases. First, exploratory factor analyses (EFAs) were conducted on Sample 1 to evaluate dimensionality and identify the underlying factor structures. Second, confirmatory factor analyses (CFAs) were fitted on Sample 2 to confirm the hypothesized higher-order structures. Third, measurement invariance across countries (Israel vs. United States) was tested. Strict (residual) invariance was not tested, because equality of residual variances is not required for valid latent means comparisons; scalar invariance is sufficient for that purpose (Putnick & Bornstein, 2016; Vandenberg & Lance, 2000). Group means in this study were conducted on latent means rather than on observed composite scores. Finally, latent means comparisons were conducted on the full, combined dataset to evaluate country-level differences.

Exploratory models were estimated using Principal Axis Factoring (PAF) with Promax (oblique) rotation. Confirmatory models were estimated in the lavaan package using a robust weighted least square estimator (WLSMV) for each scale. Model fit was evaluated against conventional benchmarks for CFI, TLI, RMSEA, and SRMR, and nested model comparisons used robust chi-square difference tests together with the change-in-fit criteria of Chen (F. F. Chen, 2007).

# 4. Results

## 4.1 Factorability and Scale Refinement

Prior to extracting factors, the factorability of the 13-item correlation matrices for both scales was evaluated using Sample 1 ($N = 231$). For both scales, determinants exceeded the 0.00001 threshold, indicating the absence of severe multicollinearity. Bartlett's tests of sphericity were significant ($p < .001$) for both, and the overall Kaiser-Meyer-Olkin (KMO) measures of sampling adequacy were high (FAI KMO = 0.92; IAI KMO = 0.89). During model refinement, three poorly performing items were iteratively removed from each scale (Items 5, 9, and 12).

### 4.1.1 Frequency of AI Use: Initial Refinement and Dimensionality

The initial structural investigation for the FAI scale aimed to resolve competing factor configurations observed in Sample 1 ($N = 231$). The original and revised Minimum Average Partial (MAP) tests and a visual inspection of the scree plot suggested a multi-factor underlying structure, whereas a strong primary eigenvalue ($\lambda_1 = 6.75$, accounting for 52% of the initial variance) pointed toward a highly parsimonious, dominant general factor. To reconcile these indices, a systematic multi-stage extraction comparison was conducted utilizing Principal Axis Factoring (PAF) and an oblique Promax rotation.

First, a strict 1-factor model was extracted to test a completely unidimensional behavioral framework. This 1-factor model generated poor global fit indices: $\chi^2(65) = 403.21$, $p < .001$; CFI = 0.894; TLI = 0.872; RMSEA = 0.107; and RMSR = 0.060. Both the CFI and TLI dropped substantially below the standard conservative threshold of .90, and the RMSEA exceeded the severe .10 cutoff, indicating an unacceptable level of unexplained residual variance. Extracted communalities revealed severe measurement contamination, particularly for Item FAI12 (“Generating similar practice problems”), which displayed an extraction communality of 0.14, signifying that a general behavior factor explained almost none of its variance.

To resolve this lack of fit, an alternative 3-factor EFA was executed. Extracting a 3-factor behavioral model improved global fit statistics substantially: $\chi^2(42) = 117.82$, $p < .001$; CFI = 0.976; TLI = 0.956; RMSEA = 0.063; and RMSR = 0.024. However, an inspection of the rotated pattern matrix exposed localized over-factoring vulnerabilities due to extracting a third factor from an initial eigenvalue below unity (0.79). This forced extraction caused the behavioral variance to split artificially, producing a highly unstable single-item factor where Item FAI3 (“Receiving physics concept explanations”) loaded uniquely at 0.87, alongside severe, widespread cross-loadings across items FAI1, FAI2, FAI4, FAI5, FAI9, and FAI10.

Systematic item reduction was therefore conducted. Items FAI5 (“Requesting clarification”), FAI9 (“Checking correctness”), and FAI12 (“Generating practice problems”) were removed due to poor communalities and cross-loadings. This revealed a clear loading pattern, in which the 10 remaining items cleanly mapped onto three behavior factors: Conceptual Scaffolding (Items 2, 3, 4, 10), Technical Tasks (Items 8, 11, 13), and Explicit Guidance (Items 1, 6, 7).

### 4.1.2 Integrity Perceptions: Initial Refinement and Dimensionality

As with the frequency scale, the structural investigation for the IAI scale aimed to resolve competing factor retention criteria observed in Sample 1. While the original and revised MAP tests and a visual inspection of the scree plot suggested a 3-factor underlying structure, the Kaiser criterion (eigenvalues $> 1.0$) and a principal component analysis parallel analysis pointed toward a more parsimonious 2-factor solution.

We began by extracting a 2-factor model to test the lower dimensional structure supported by the parallel analysis. This 2-factor model captured a baseline cumulative variance of 60%, but an assessment of the global fit metrics indicated a severe, unacceptable lack of fit against standard thresholds: $\chi^2(53) = 266.370$, $p < .001$; CFI = 0.864; TLI = 0.800; RMSEA = 0.133; RMSR = 0.066; and BIC = −21.848. Both the CFI and TLI dropped substantially below the standard .90 threshold, and the RMSEA exceeded the severe .10 cutoff. Widespread cross-loadings emerged across items IAI1, IAI9, IAI10, and IAI11, failing to achieve simple structure.

Because the 2-factor model demonstrated structural misfit, an alternative 3-factor EFA was extracted. Allowing this third latent dimension to emerge improved global model fit across every parameter: $\chi^2(42) = 120.970$, $p < .001$; CFI = 0.950; TLI = 0.907; RMSEA = 0.091; RMSR = 0.035; and BIC = −107.429. The total explained variance rose from 60% to 69%, while the information criteria dropped substantially ($\Delta$BIC = −85.581), demonstrating a favorable statistical trade-off.

However, despite excellent global fit indices, the rotated pattern matrix exposed localized item vulnerability. Item IAI5 (“Clarification/Rephrasing”) exhibited an ambiguous cross-loading profile, loading at .42 on Factor 1 and .41 on Factor 3. Concurrently, item IAI9 (“Checking correctness”) cross-loaded heavily across Factor 1 (.41) and Factor 2 (.38). Symmetrically duplicating the item-reduction protocol applied to the frequency scale, items IAI5 and IAI9 were pruned from the scale, yielding an initial 11-item matrix. While Item 12 (“Generating similar practice problems”) loaded highly on its target factor during this exploratory stage and was initially retained, subsequent baseline testing exposed structural vulnerabilities that required its post-hoc removal.

## 4.2 Baseline Confirmatory Factor Analysis, Post Hoc Pruning, and Final Factor Alignment

To cross-validate the initial 11-item structural configurations, confirmatory factor analyses were executed on the independent validation sample (Sample 2, $N = 231$) using the lavaan package. Parameters were estimated using a robust weighted least squares estimator (WLSMV) for the FAI scale and a diagonally weighted least squares (DWLS) estimator with robust corrections for the IAI scale.

### 4.2.1 Integrity Perceptions: Post Hoc Refinement and Second-Order Derivation

The initial baseline estimation on Sample 2 using the 11-item exploratory structure revealed a severe Heywood case. This was characterized by an impossible negative residual variance for item IAI12 (−0.054) and an inflated standardized loading exceeding unity (1.027) (Kline, 2016; Nye, 2023). Diagnostic tracking indicated that extreme multicollinearity between Factor 1 and Factor 3 ($r = 0.952$) in this sample was causing localized mathematical instability around this specific indicator, which in turn prevented matrix convergence.

To establish a stable, mathematically viable baseline model suitable for multi-group comparison, item IAI12 was permanently removed from the scale. This final item removal resolved the Heywood case, yielding a fully converged, robust 10-item baseline model across the three factors: $\chi^2(32) = 45.090$, $p = .063$; CFI = 0.998; TLI = 0.998; RMSEA = 0.042; and SRMR = 0.054. Re-estimating this finalized 10-item framework using the WLSMV estimator with robust corrections yielded excellent global fit indices: scaled CFI = 0.986, scaled TLI = 0.981, robust CFI = 0.924, robust TLI = 0.894, scaled RMSEA = 0.083 ($CI_{90\%}$ [0.061, 0.105]), and SRMR = 0.054. The robust RMSEA was elevated (.148) due to a known upward bias which occurs under WLSMV estimation in models with low degrees of freedom and moderate sample size (Savalei, 2018). Re-estimating the EFA on Sample 1 with the finalized 10-item dataset, yielded a clean simple structure with a cumulative variance explained of 72% and primary factor loadings exceeding 0.60.

To represent the structural model for integrity perceptions, a hierarchical second-order factor model was derived (Integrity Perception). The first-order subscales loaded heavily onto the overarching second-order construct with robust standardized values: Low-Risk Conceptual Assistance (Items 1, 2, 3, 4) onto Integrity Perception = 0.952 ($R^2 = .906$), Substitution (Items 6, 7, 8) onto Integrity Perception = 0.921 ($R^2 = .848$), and Supplementary Assistance (Items 10, 11, 13) onto Integrity Perception = 0.970 ($R^2 = .941$). The specified model is shown in Figure 2, and the standardized solution in Figure 4.

### 4.2.2 Frequency of AI Use: Post Hoc Alignment and Second-Order Derivation

Following the removal of Item 12 on the integrity side, Item FAI12 was symmetrically removed from the frequency scale to freeze an identical, balanced 10-item core task mapping across both arms of the survey instrument. The baseline CFA for the optimized 10-item frequency scale on Sample 2 demonstrated exceptional global fit to the independent data: scaled $\chi^2(33) = 90.038$, $p < .001$; robust CFI = 0.942, robust TLI = 0.920, robust RMSEA = 0.115 (90% CI [0.088, 0.142]), and SRMR = 0.041. Under the WLSMV estimation with moderate sample size ($N = 230$) and low degrees of freedom ($df = 33$), Robust RMSEA is known to have a severe upward bias (Savalei, 2018). Given that all other global fit indices fall in the ideal range, we conclude that the overall fit of our model is strong. All standardized item loadings were highly significant ($p < .001$), with the loadings for Conceptual Scaffolding ranging from 0.789 to 0.836 ($R^2$ ~ 62% - 70%); loadings for Technical Tasks ranging from 0.663 to 0.813 ($R^2$ ~ 44% - 66%); and loadings for Explicit Guidance ranging from 0.851 to 0.891 ($R^2$ ~ 72% - 79%) confirming strong convergent validity.

High latent factor correlations were observed between the first-order constructs: ($\varphi$ = 0.837 – 0.916). Because these first-order subscales share a large proportion of overlapping variance, a hierarchical second-order factor model was fitted to represent the underlying structure. To resolve the Heywood case, the residual variance of Conceptual Scaffolding was constrained to zero, anchoring its standardized loading onto the higher-order factor at 1.000. In this structure, the three first-order factors load onto a single overarching second-order latent construct, Frequency of AI Use. The second-order structural loadings were high and stable: Conceptual Scaffolding (Items 2, 3, 4, 10) onto Frequency of AI Use = 1.000, Technical Tasks (Items 8, 11, 13) onto Frequency of AI Use = 0.914, and Explicit Guidance (Items 1, 6, 7) onto Frequency of AI Use = 0.916. This structure indicates that student AI use frequency behaves as an integrated, hierarchical construct. The specified model is shown in Figure 1, and the standardized solution in Figure 3.

Together, these results answer Research Questions 1 and 2. Neither scale is adequately described by a single flat factor at the item level; each is described by one overarching second-order construct standing above three task-defined first-order factors. The final symmetrical item-to-factor mapping is given in Table 2. The standardized loadings and explained variance at both levels for the FAI scale are given in Table 7a while Table 7b shows the standardized loadings and explained variance at both levels for the IAI scale.

**Table 2**

*The 13 Homework Task Items and Their Assigned Factors in the Frequency of AI Use (FAI) and Integrity Perceptions of AI Use (IAI) Scales*

| Item | Wording | FAI scale: assigned factor | IAI scale: assigned factor |
| --- | --- | --- | --- |
| 1 | Receiving a hint for the solution | Explicit Guidance | Low-Risk Conceptual Assistance |
| 2 | Conducting brainstorming about the problem | Conceptual Scaffolding | Low-Risk Conceptual Assistance |
| 3 | Receiving explanations of physics concepts needed for the solution | Conceptual Scaffolding | Low-Risk Conceptual Assistance |
| 4 | Receiving reminders of relevant formulas | Conceptual Scaffolding | Low-Risk Conceptual Assistance |
| 5 | Requesting clarification or rephrasing of the question wording | Not retained | Not retained |
| 6 | Requesting a complete solution to the problem (pasting the full question) | Explicit Guidance | Substitution |
| 7 | Receiving step-by-step guidance throughout the solution | Explicit Guidance | Substitution |
| 8 | Receiving help with technical mathematical steps (calculations, integrals) | Technical Tasks | Substitution |
| 9 | Checking correctness of the solution | Not retained | Not retained |
| 10 | Receiving an explanation of the final result | Conceptual Scaffolding | Supplementary Assistance |
| 11 | Requesting alternative solution methods | Technical Tasks | Supplementary Assistance |
| 12 | Generating similar practice problems | Not retained | Not retained |
| 13 | Creating graphs or visualizations for illustration | Technical Tasks | Supplementary Assistance |

*Note.* Items marked "Not retained" were removed during scale refinement (see Factorability and Scale Refinement).

The pattern matrices for the two finalized 10-item exploratory solutions are reported in Tables 3 and 5. In both scales every item attained its highest loading on its assigned factor, with negligible cross-loadings, confirming that simple structure was achieved after item reduction. Loading polarity in these solutions is an arbitrary artifact of extraction: a negative sign indicates only that a factor was extracted in the direction opposite to the scale, and it does not alter the interpretation of which items group together.

**Table 3**

*EFA Pattern Matrix for the Frequency of AI Use (FAI) Scale*

| Item | Factor 1 (Conceptual Scaffolding) | Factor 2 (Technical Tasks) | Factor 3 (Explicit Guidance) |
| --- | ---: | ---: | ---: |
| FAI3 | **1.03** | −0.11 | −0.07 |
| FAI10 | **0.66** | 0.24 | −0.06 |
| FAI4 | **0.45** | 0.24 | 0.08 |
| FAI2 | **0.39** | 0.10 | 0.32 |
| FAI13 | −0.13 | **0.83** | −0.09 |
| FAI11 | 0.03 | **0.62** | 0.14 |
| FAI8 | 0.19 | **0.42** | 0.19 |
| FAI6 | −0.15 | 0.06 | **0.99** |
| FAI7 | 0.30 | 0.02 | **0.56** |
| FAI1 | 0.31 | 0.01 | **0.54** |

The item numbers correspond to the item numbers from Table 2 (e.g. FAI3 uses the same wording as Item 3 in Table 2). Primary factor loadings are in boldface. Items FAI5, FAI9, and FAI12 were removed prior to this final model.

As shown in Table 4, the three extracted factors for the Frequency of AI Use scale exhibited strong, positive correlations with one another. The inter-factor correlations ranged from 0.65 (between Technical Tasks and Explicit Guidance) to 0.73 (between Conceptual Scaffolding and Explicit Guidance). These robust associations indicate a high degree of shared variance among the subdimensions. The magnitude of these relationships theoretically and empirically supports the specification of a higher-order, general construct representing overarching Frequency of AI Use.

**Table 4**

*EFA Factor Correlations for the Frequency of AI Use (FAI) Scale*

| Factor | 1 | 2 | 3 |
| --- | ---: | ---: | ---: |
| 1. Conceptual Scaffolding | 1.00 | | |
| 2. Technical Tasks | 0.66 | 1.00 | |
| 3. Explicit Guidance | 0.73 | 0.65 | 1.00 |

**Table 5**

*EFA Pattern Matrix for the Integrity Perceptions (IAI) Scale*

| Item | Factor 1 (Low-Risk Conceptual Assistance) | Factor 2 (Substitution) | Factor 3 (Supplementary Assistance) |
| --- | ---: | ---: | ---: |
| IAI2 | **0.87** | −0.02 | −0.03 |
| IAI1 | **0.76** | −0.24 | −0.10 |
| IAI3 | **0.67** | 0.15 | 0.30 |
| IAI4 | **0.63** | 0.05 | 0.28 |
| IAI6 | 0.11 | **−0.85** | −0.14 |
| IAI7 | −0.09 | **−0.80** | 0.17 |
| IAI8 | 0.01 | **−0.56** | 0.28 |
| IAI11 | 0.01 | −0.05 | **0.77** |
| IAI10 | −0.01 | −0.06 | **0.76** |
| IAI13 | 0.17 | 0.02 | **0.44** |

The item numbers correspond to the item numbers from Table 2 (e.g. IAI2 uses the same wording as Item 2 in Table 2). Primary factor loadings are in boldface. Items IAI5, IAI9, and IAI12 were removed prior to this final model.

As shown in Table 6, the three extracted factors for the Integrity Perceptions scale demonstrated moderate to strong associations, with absolute correlation values ranging from 0.39 to 0.59. The negative correlation coefficients observed between Substitution (Factor 2) and the other two factors are a structural artifact of the Promax rotation and extraction polarity: items on Factor 2 loaded positively, whereas items on Factors 1 and 3 loaded negatively. When interpreting the absolute magnitude of these relationships, the constructs share substantial conceptual overlap. This shared variance empirically justifies the subsequent modeling of an overarching, second-order Integrity Perception factor.

**Table 6**

*EFA Factor Correlations for the Integrity Perceptions (IAI) Scale*

| Factor | 1 | 2 | 3 |
| --- | ---: | ---: | ---: |
| 1. Low-Risk Conceptual Assistance | 1.00 | | |
| 2. Substitution | −0.39 | 1.00 | |
| 3. Supplementary Assistance | 0.59 | −0.44 | 1.00 |

Negative correlations are a structural artifact of the extraction polarity: items on Factors 1 and 3 loaded negatively, whereas items on Factor 2 loaded positively.

**Table 7a**

*Standardized Parameter Loadings for the FAI Scale*

| Construct and Indicator | *Loading* ($\lambda$) | *SE* | $z$ | $p$ | $R^2$ |
|---|---|---|---|---|---|
| **Frequency of AI Use (Second-Order Factor)** | | | | | |
| Conceptual Scaffolding Sub-factor | 1.000 | — | — | — | 1.000 |
| Technical Tasks Sub-factor | .914 | .085 | 6.62 | < .001 | .835 |
| Explicit Guidance Sub-factor | .916 | .140 | 7.37 | < .001 | .839 |
| **Conceptual Scaffolding (First-Order Factor)** | | | | | |
| FAIU3 | .821 | — | — | — | .675 |
| FAIU10 | .836 | .125 | 8.46 | < .001 | .699 |
| FAIU2 | .820 | .116 | 8.56 | < .001 | .672 |
| FAIU4 | .789 | .087 | 10.23 | < .001 | .623 |
| **Technical Tasks (First-Order Factor)** | | | | | |
| FAIU13 | .663 | — | — | — | .439 |
| FAIU11 | .726 | .168 | 7.11 | < .001 | .527 |
| FAIU8 | .813 | .244 | 6.48 | < .001 | .662 |
| **Explicit Guidance (First-Order Factor)** | | | | | |
| FAIU6 | .851 | — | — | — | .725 |
| FAIU7 | .878 | .133 | 8.53 | < .001 | .772 |
| FAIU1 | .891 | .159 | 7.57 | < .001 | .793 |

All estimates represent completely standardized parameter moments (Std.all). Dashers (—) represent parameters that were fixed to 1.000 in their raw unstandardized form for model scaling.

**Table 7b**

*Standardized Parameter Loadings for the IAI Scale*

| Construct and Indicator | *Loading* ($\lambda$) | *SE* | $z$ | $p$ | $R^2$ |
| --- | --- | --- | --- | --- | --- |
| **Integrity Perception (Second-Order Factor)** | | | | | |
| Low-Risk Assistance Sub-factor | .952 | — | — | — | .906 |
| Substitution Sub-factor | .921 | .207 | 5.21 | < .001 | .848 |
| Supplementary Assistance Sub-factor | .970 | .165 | 6.89 | < .001 | .941 |
| **Low-Risk Conceptual Assistance (First-Order Factor)** | | | | | |
| IAI1 | .808 | — | — | — | .653 |
| IAI2 | .896 | .248 | 5.94 | < .001 | .803 |
| IAI3 | .894 | .230 | 6.33 | < .001 | .800 |
| IAI4 | .861 | .192 | 6.42 | < .001 | .742 |
| **Substitution (First-Order Factor)** | | | | | |
| IAI6 | .837 | — | — | — | .701 |
| IAI7 | .895 | .282 | 4.65 | < .001 | .802 |
| IAI8 | .874 | .226 | 5.21 | < .001 | .764 |
| **Supplementary Assistance (First-Order Factor)** | | | | | |
| IAI10 | .838 | — | — | — | .702 |
| IAI11 | .864 | .180 | 6.23 | < .001 | .747 |
| IAI13 | .709 | .124 | 5.27 | < .001 | .502 |

All estimates represent completely standardized parameter moments (Std.all). Dashes (—) represent parameters that were fixed to 1.000 in their raw unstandardized form for model scaling.

## 4.3 Reliability

Internal consistency was evaluated using McDonald's omega ($\omega$) derived from the CFA parameter estimates, as omega avoids the restrictive tau-equivalence assumptions of Cronbach's alpha (McNeish, 2018). For the FAI scale, composite reliability was strong across dimensions: Conceptual Scaffolding ($\omega = .875$), Technical Tasks ($\omega = .732$), and Explicit Guidance ($\omega = .878$). Furthermore, the second-order construct, Frequency of AI Use, exhibited excellent overall composite reliability ($\omega = .912$), supporting the use of both subscale scores and a total composite score. For the IAI scale, reliability was similarly acceptable to strong: Low-Risk Conceptual Assistance ($\omega = .87$), Substitution ($\omega = .87$), and Supplementary Assistance ($\omega = .76$).

## 4.4 Cross-Cultural Measurement Invariance

Using the finalized 10-item structures, we used multi-group CFA (MG-CFA) across the grouping variable (country) to evaluate cross-cultural measurement invariance. Unlike the exploratory and confirmatory analyses in Sections 4.1 and 4.2, which used two independent half-samples, the invariance models were estimated on the full sample of United States ($N = 272$) and Israeli ($N = 190$) undergraduate students.

For both the FAI and IAI scales, measurement invariance testing was conducted using WLSMV estimation with theta parameterization (Wu & Estabrook, 2016). A four-step hierarchical MG-CFA sequence for second-order factor models was evaluated: Model 1 (configural), Model 2 ($1^{st}$-order metric and threshold invariance), Model 3 ($1^{st}$- and $2^{nd}$-order metric invariance), and Model 4 ($1^{st}$- and $2^{nd}$-order scalar invariance) (F. F. Chen et al., 2005; Svetina et al., 2020). Due to the scaled chi-square difference test’s ($\Delta\chi^2$) sensitivity to sample size and tendency to over-reject invariant models under WLSMV estimation (Sass et al., 2014), measurement invariance was mainly evaluated using changes in the values of select fit indices with the following conservative cutoff values to indicate that invariance is supported: $\Delta\text{CFI} \geq -.010$, $\Delta\text{RMSEA} \leq +.015$, and $\Delta\text{SRMR} \leq +.030$ (for metric invariance) or $\leq +.010$ (for scalar invariance) (F. F. Chen, 2007; Cheung & Rensvold, 2002; Rutkowski & Svetina, 2014). Fit statistics and model comparisons for all eight models are reported in Table 8.

### 4.4.1 Frequency of AI Use

Configural Invariance (Model 1): In order to test for configural invariance, we specified an unrestricted baseline model where the fixed and free factor loadings for the first- and second-order factor loadings were constrained to be the same across groups. This model fit the data adequately: $\chi^2_{\text{scaled}}(66) = 251.12$, $p < .001$; $\text{CFI}_{\text{robust}} = .902$; $\text{TLI}_{\text{robust}} = .867$; $\text{RMSEA}_{\text{robust}} = .138$; $\text{SRMR} = .053$, confirming that AI use frequency had the same structure among both US and Israeli students (Horn & Mcardle, 1992). The elevated $\text{RMSEA}_{\text{robust}}$ was expected given the well-documented upward bias inherent to $\text{RMSEA}_{\text{robust}}$ under WLSMV estimation applied to samples with moderate size and smaller number of degrees of freedom (Savalei, 2018).

$1^{st}$-Order Metric Invariance (Model 2): In testing for this level of invariance, all first-order item loadings and thresholds were constrained to be equal across groups (Svetina et al., 2020; Wu & Estabrook, 2016). This model was nested within Model 1. This constraint produced a non-significant Satorra-Bentler scaled chi-square difference test $\Delta\chi^2(27) = 33.44$, $p = .183$ (Satorra & Bentler, 2010) along with strong model fit indices ($\text{CFI}_{\text{robust}} = .919$, $\text{TLI}_{\text{robust}} = .922$, $\text{RMSEA}_{\text{robust}} = .141$, and $\text{SRMR} = .053$) and a notable improvement in global model fit ($\Delta\text{CFI} = +.017$, $\Delta\text{TLI} = +.055$, $\Delta\text{RMSEA} = +.003$, $\Delta\text{SRMR} = .000$). Taken together, these results strongly support first-order metric and threshold invariance according to the criteria specified in Section 4.4. This confirms that the $1^{st}$-order factor loadings for the FAI scale are equivalent for both the US and Israeli groups.

$1^{st}$- and $2^{nd}$-Order Metric Invariance (Model 3): Testing this level of invariance involved constraining the second-order factor loadings to be equal across groups. This model was nested within Model 2 and yielded nearly identical global model fit ($CFI_{robust} = .918$; $TLI_{robust} = .922$; $RMSEA_{robust} = .140$; $SRMR = .055$). The changes in fit indices were well inside our cutoff values ($\Delta CFI = -.001$, $\Delta RMSEA = -.001$, $\Delta SRMR = +.002$). This establishes that second-order metric invariance was retained indicating that the overarching Frequency of AI Use construct relates to its three first-order factors equivalently among the US and Israeli groups (F. F. Chen et al., 2005).

$1^{st}$- and $2^{nd}$-Order Scalar Invariance (Model 4): In order to test scalar invariance, we constrained Model 3 further by forcing item intercepts and first-order intercepts to be equal across groups. This model maintained strong fit ($\chi^2_{scaled}(104) = 413.11$, $p < .001$; $CFI_{robust} = .919$; $TLI_{robust} = .930$; $RMSEA_{robust} = .142$; $SRMR = .056$). Though the $\Delta \chi^2_{scaled}$ was statistically significant ($\Delta \chi^2_{scaled}(9) = 98.38$, $p < .001$), consistent with a known sensitivity of WLSMV $\Delta \chi^2$ tests to minor intercept differences in moderate-large samples (Sass et al., 2014), incremental comparative fit slightly improved ($\Delta CFI = +.001$, $\Delta TLI = +.008$) and changes in RMSEA ($\Delta RMSEA = +.002$) and SRMR ($\Delta SRMR = +.001$) were below recommended cutoff values for scalar invariance (F. F. Chen, 2007; Cheung & Rensvold, 2002). These results suggest that the mean differences in the Frequency of AI Use construct capture all mean differences in the shared variance of the items meaning that cross-cultural latent mean comparisons are permitted for this study (F. F. Chen et al., 2005; Putnick & Bornstein, 2016).

### 4.4.2 Integrity Perception of AI Use

The same measurement invariance testing was conducted for the IAI scale.

Configural Invariance (Model 1): The IAI scale’s configural model demonstrated structural equivalence across both groups simultaneously ($\chi^2_{scaled}(64) = 186.37$, $p < .001$; $CFI_{robust} = .910$; $TLI_{robust} = .874$; $RMSEA_{robust} = .155$; $SRMR = .060$), demonstrating that the 10-item, three-subfactor second-order framework operates under the same basic conceptual structure in both groups.

$1^{st}$-Order Metric Invariance (Model 2): For the IAI scale, constraining item factor loadings and ordinal thresholds to equality across countries produced a non-significant Satorra–Bentler scaled chi-square difference test ($\Delta \chi^2_{scaled}(27) = 24.62$, $p = .596$) and a substantial gain in incremental fit ($\Delta CFI = +.034$, $\Delta TLI = +.071$, $\Delta RMSEA = +.004$, $\Delta SRMR = .000$; $CFI_{robust} = .944$, $TLI_{robust} = .945$, $RMSEA_{robust} = .159$, $SRMR = .060$), establishing full item-level invariance between the US and Israeli students in this study (Svetina et al., 2020; Wu & Estabrook, 2016).

$1^{st}$- and $2^{nd}$-Order Metric Invariance (Model 3): adding equality constraints on the higher-order structural loadings connecting the three subdomains (Low-Risk Assistance, Substitution, Supplementary Assistance) to the overarching Integrity Perception factor. This constraint resulted in a non-significant scaled chi-square difference ($\Delta\chi^2(2) = 1.67$, $p = .434$) and negligible shifts in approximate fit ($\Delta\text{CFI} = -.001$, $\Delta\text{RMSEA} = -.002$, $\Delta\text{SRMR} = .000$; $\text{CFI}_{\text{robust}} = .943$, $\text{TLI}_{\text{robust}} = .945$, $\text{RMSEA}_{\text{robust}} = .157$, $\text{SRMR} = .060$), indicating that the Integrity Perception of AI construct relates to the underlying subscales identically among our US and Israeli samples.

$1^{st}$- and $2^{nd}$-Order Scalar Invariance (Model 4): Finally, we constrained item intercepts and first-order factor intercepts to be equal across countries. The $\Delta \chi^2_{\text{scaled}}$ test reached nominal statistical significance ($\Delta\chi^2(9) = 19.12$, $p = .024$), which is expected for reasons explained in Section 4.4.1. Evaluating alternative fit indices showed that global comparative fit improved ($\Delta\text{CFI} = +.012$, $\Delta\text{TLI} = +.016$) and changes in RMSEA ($\Delta\text{RMSEA} = -.001$) and SRMR ($\Delta\text{SRMR} = +.001$) remained negligible ($\text{CFI}_{\text{robust}} = .955$, $\text{TLI}_{\text{robust}} = .961$, $\text{RMSEA}_{\text{robust}} = .156$, $\text{SRMR} = .061$). Because these shifts easily satisfied established evaluation guidelines ($\Delta\text{CFI} \geq -.010$, $\Delta\text{RMSEA} \leq +.015$, $\Delta\text{SRMR} \leq +.010$), full hierarchical measurement invariance was established for the IAI scale (F. F. Chen, 2007; Cheung & Rensvold, 2002). This confirms that latent mean scores can be directly compared across groups addressing Research Question 3.

**Table 8**

*Hierarchical Measurement Invariance Across Israel and the United States for the FAI and IAI Scales*

| Scale | *Model (Invariance Level)* | $\chi^2_{scaled}$ | $df$ | $p$ | $CFI_{robust}$ | $TLI_{robust}$ | $RMSEA_{robust}$ | *SRMR* | *Model Comparison* | $\Delta\chi^2$ | $\Delta df$ | $p(\Delta\chi^2)$ | $\Delta CFI$ | $\Delta SRMR$ |
|---|---|---|---|---|---|---|---|---|---|---|---|---|---|---|
| **Frequency of AI Use (FAI)** | | | | | | | | | | | | | | |
| | Model 1 (configural) | 251.12 | 66 | < .001 | .902 | .867 | .138 | .053 | — | — | — | — | — | — |
| | Model 2 (1st-order metric & threshold) | 267.04 | 93 | < .001 | .919 | .922 | .141 | .053 | M2 vs. M1 | 33.44 | 27 | .183 | +.017 | .000 |
| | Model 3 (1st- and 2nd-order metric) | 282.37 | 95 | < .001 | .918 | .922 | .140 | .055 | M3 vs. M2 | 13.41 | 2 | .001 | -.001 | +.002 |
| | Model 4 (1st- and 2nd-order scalar) | 413.11 | 104 | < .001 | .919 | .930 | .142 | .056 | M4 vs. M3 | 98.38 | 9 | < .001 | +.001 | +.001 |
| **Integrity Perception of AI (IAI)** | | | | | | | | | | | | | | |
| | Model 1 (configural) | 186.37 | 64 | < .001 | .910 | .874 | .155 | .060 | — | — | — | — | — | — |
| | Model 2 (1st-order metric & threshold) | 204.69 | 91 | < .001 | .944 | .945 | .159 | .060 | M2 vs. M1 | 24.62 | 27 | .596 | +.034 | .000 |
| | Model 3 (1st- and 2nd-order metric) | 196.63 | 93 | < .001 | .943 | .945 | .157 | .060 | M3 vs. M2 | 1.67 | 2 | .434 | -.001 | .000 |
| | Model 4 (1st- and 2nd-order scalar) | 206.61 | 102 | < .001 | .955 | .961 | .156 | .061 | M4 vs. M3 | 19.12 | 9 | .024 | +.012 | +.001 |

*Note.* FAI = Frequency of AI Use Scale ($n = 398$; Israel $n = 199$, United States $n = 199$); IAI = Integrity Perception of AI Scale. All models were estimated using weighted least squares mean and variance adjusted (WLSMV) estimation with theta parameterization. Scaled chi-square ($\chi^2$scaled), Satorra (2000) scaled chi-square difference tests ($\Delta\chi^2$), and robust fit indices (CFI, TLI, RMSEA) are reported. In the FAI models, the residual variance of Conceptual Scaffolding was fixed to zero across groups due to a Heywood case.

## 4.5 Cross-Cultural Latent Means Comparisons

Once $1^{st}$- and $2^{nd}$- order scalar invariance was established for each instrument, latent means analyses were conducted to evaluate group differences between Israel and the United States in order to address Research Question 4. For these analyses, the Israeli sample ($N = 190$) served as the reference group and its latent mean was set to zero ($\kappa_1 = 0.000$). The estimates ($\kappa_2$’s) for the US sample ($N = 272$) represent the latent mean differences relative to the Israeli group. For each instrument, the second-order and first- order latent means were estimated in separate CFA models: a hierarchical second-order model, and a correlated three-factor first order model in order to ensure model identification. The models were estimated using WLSMV estimation with theta parameterization.

### 4.5.1 Frequency of AI Use

Table 9 displays the latent means comparison results for the FAI scale. For the overarching second-order factor measuring overall frequency of AI use, US undergraduates reported significantly lower usage than their Israeli peers ($\kappa_2 = -1.177$, $SE = 0.146$, $z = -8.043$, $p < .001$), representing a large effect size ($d = -1.02$).

To examine how this pattern held across specific forms of coursework assistance, we evaluated the three first-order subscales (Table 9). US students reported significantly lower usage across all three subdomains ($p < .001$), with effect sizes ranging from medium-to-large to large depending on task type.

The largest difference is seen in Explicit Guidance ($\kappa_2 = -2.145$, $SE = 0.282$, $z = -7.600$, $p < .001$, $d = -1.19$), indicating that Israeli students relied substantially more on AI for direct prompt execution and step-by-step guidance. A large difference was also observed for Technical Tasks, such as receiving assistance with calculations or computational work ($\kappa_2 = -0.753$, $SE = 0.124$, $z = -6.098$, $p < .001$, $d = -1.00$). Finally, Conceptual Scaffolding showed a medium-to-large gap ($\kappa_2 = -0.982$, $SE = 0.150$, $z = -6.550$, $p < .001$, $d = -0.80$), reflecting a somewhat smaller, though still pronounced, difference when students used AI for conceptual hints or structuring their initial approach to physics problems.

**Table 9**

*Frequency of AI Use: Cross-Country Latent Means Comparisons (Reference: Israel = 0)*

| Latent factor / subscale | *Israel mean* ($\kappa_1$) | *US mean* ($\kappa_2$) | *SE* | $z$ | $p$ | *Result (Effect Size)* |
|---|---|---|---|---|---|---|
| **Second-Order Factor** | | | | | | |
| Frequency of AI Use (FAI) | 0.000 | -1.177 | 0.146 | -8.043 | < .001 | 0 higher (d = -1.02, Large) |
| **First-Order Subscales** | | | | | | |
| Conceptual Scaffolding | 0.000 | -0.982 | 0.150 | -6.550 | < .001 | 0 higher (d = -0.80, Medium–Large) |
| Technical Tasks | 0.000 | -0.753 | 0.124 | -6.098 | < .001 | 0 higher (d = -1.00, Large) |
| Explicit Guidance | 0.000 | -2.145 | 0.282 | -7.600 | < .001 | 0 higher (d = -1.19, Large) |

*Note.* Israel is the reference group with latent means fixed at zero.

### 4.5.2 Integrity Perceptions

The latent means analysis for the academic integrity perception scale revealed a consistent inverse cross-cultural pattern. Relative to the Israeli sample, the United States sample demonstrated systematically higher baseline severity judgments across both the overarching construct and all three first-order dimensions (Table 10).

At the overarching second-order construct level, the United States sample exhibited a significantly higher baseline perception of academic integrity violation severity relative to the Israeli sample ($\kappa_2 = +1.213$, $SE = 0.225$, $z = 5.395$, $p < .001$), corresponding to a large effect size ($d = 0.89$).

This elevation in perceived severity among United States respondents was mirrored across all three underlying first-order subscales. Specifically, the United States sample scored significantly higher on Supplementary Assistance ($\kappa_2 = +1.043$, $SE = 0.217$, $z = 4.800$, $p < .001$, $d = 0.99$), Low-Risk Assistance ($\kappa_2 = +1.212$, $SE = 0.277$, $z = 4.376$, $p < .001$, $d = 0.80$), and Substitution ($\kappa_2 = +1.275$, $SE = 0.244$, $z = 5.228$, $p < .001$, $d = 0.75$).

Together, these findings provide evidence of a systemic cross-cultural divergence in academic integrity norms and AI adoption: United States physics undergraduates maintain a significantly stricter threshold regarding what constitutes an academic integrity breach when using AI tools and correspondingly report lower AI usage frequency across all task categories.

**Table 10**

*Cross-Cultural Latent Mean Comparisons Between Israeli and US Samples*

| Latent factor / subscale | *Israel mean* ($\kappa_1$) | *US mean* ($\kappa_2$) | *SE* | $z$ | $p$ | *Result (Effect Size)* |
|---|---|---|---|---|---|---|
| **Second-Order Factor** | | | | | | |
| Integrity Perception (IAI) | 0.000 | 1.213 | 0.225 | 5.395 | $< .001$ | 1 higher (d = 0.89, Large) |
| **First-Order Subscales** | | | | | | |
| Low-Risk Assistance | 0.000 | 1.212 | 0.277 | 4.376 | $< .001$ | 1 higher (d = 0.80, Medium–Large) |
| Substitution | 0.000 | 1.275 | 0.244 | 5.228 | $< .001$ | 1 higher (d = 0.75, Medium–Large) |
| Supplementary Assistance | 0.000 | 1.043 | 0.217 | 4.800 | $< .001$ | 1 higher (d = 0.99, Large) |

*Note.* Israel is the reference group with latent means fixed at zero. Higher values indicate that a behavior is judged a more severe violation of academic integrity.

## 5. Limitations

Several limitations should be kept in mind when interpreting our results. They concern the samples and study design, the development of the models, and the translation of the survey.

The first set concerns the samples and study design. Each country was represented by students at a single university who participated through convenience sampling, so institution and country are confounded. As a result, Israeli and US samples may reflect institutional factors (e.g. course structure or AI policy). Establishing measurement invariance across the two samples suggests that the instrument works in two very different settings, but the results may not generalize to other institutions, STEM courses, or countries. Future work should include multiple institutions, and institution types in each country. Additionally, responses were self-reported so students may have underreported uses they consider serious violations. The data are also cross-sectional and were collected in a time where AI tools and institutional policies were changing rapidly. Future AI models may introduce features that our current instrument items do not capture, and integrity norms may shift as policies become established. This is also what makes a validated, measurement invariant instrument valuable: it allows the same uses to be tracked over time, with confidence that changes reflect students’ behaviors rather than the instrument. Future studies should include longitudinal administration of the instrument.

The second set of limitations concerns model development. Though the three-factor structures identified in sample 1 held in sample 2, the final models included two refinements made only on sample 2: removing Item 12 and fixing the Conceptual Scaffolding loading at 1.000 to address a Heywood case. Both changes were minor and statistically motivated and neither changed the factor structure. We report them for transparency. Replication in a new sample would confirm the stability of both 10-item models. Both scales were also dominated by a strong general factor (second-order loadings of .914 to 1.000 for FAI and .921 to .970 for IAI), so subscale scores share most of their variance with the general factor. The poor fit of the one-factor FAI and two-factor IAI models suggests the subscales are not redundant, but how much unique information they contain is an open question. Finally, three uses were removed from both scales: requesting clarification of the question, checking correctness of the solution, and generating practice problems. As discussed in Section 6.1.3, these uses may not belong to one unique type of help, which identifies them as targets for future items that could separate supportive and substitutive forms of each.

The third set of limitations concerns translation. The Hebrew version was produced by a single bilingual author rather than through a team-based translation process (see Leitgöb et al., 2023 for example). The invariance results provide evidence that the items functioned equivalently across languages though cognitive interviews or back-translation could strengthen this evidence.

Despite these limitations, the paired scales offer something existing measures do not: a way to examine both how often students use AI for physics homework tasks and how seriously they judge each use, with evidence that the instrument works equivalently across two countries and two languages.

# 6. Discussion

The goal of this study was to develop an instrument in which undergraduate students rate various ways they use AI for completing their physics homework. This study resulted in the development and validation of a dual-response instrument which allows students to rate the same 10 homework uses twice: once for how often they use it (frequency of AI use) and once for how serious a violation of academic integrity they consider that use to be (integrity perception). By using exploratory factor analysis on one sample then confirmatory factor analysis on a separate second sample, we showed that both scales resolved into a factor structure with three first-order factors underlying a single second-order factor. However, the factors were not the same across the two scales. Three uses (receiving a hint, getting help with mathematical steps, and receiving an explanation of the final result) grouped with different uses depending on whether students were reporting what they were using AI for or for reporting their integrity perception of these uses (Table 2). We demonstrated measurement invariance through the second-order scalar level across the Hebrew and English versions of the instrument, allowing us to compare latent means between the Israeli and US samples. Our latent mean comparisons showed large between-country differences: US students reported less frequent AI use ($d = -1.02$) but judged these uses as more serious violations ($d = 0.89$). Below we discuss what the factor structures mean, how students use and judge AI, where use and judgement diverge, what the measurement invariance results allow, and how the Israeli and US samples differed.

## 6.1 What the Factor Structures Mean

### 6.1.1 General Factor with Distinguishable Subscales

In each scale, the second-order factor accounted for most of what the first first-order factors had in common. For the FAI, the second-order loadings were .914 (Technical Tasks) and .916 (Explicit Guidance), with the third fixed at 1.000 (Conceptual Scaffolding). The first-order factors correlated strongly (between .837 and .916). The IAI loadings were similarly high: .952 for Low-Risk Assistance, .921 for Substitution, and .970 for Supplementary Assistance. In short, students who use AI often for one type of task tend to use it for others and students who perceive one AI use as a serious violation tend to perceive others as serious violations of academic integrity also. This does not mean that the task distinctions we identified are redundant. The single-factor FAI model ($CFI = .894$) and the two-factor ISI model ($CFI = .864$) both fit poorly, suggesting that how separate these AI uses carries information that a single score would miss. The second-order factor structure was found to be the most defensible factor structure for each scale. The subscales are best understood as a profile within a strong general tendency as opposed to being viewed as independent traits. Given the strength of our general factor, an average across all 10 items on each scale provides a practical stand-in for classroom use of these scales. We make a note regarding the Conceptual Scaffolding constraint. Fixing that loading to 1.000 fixed a Heywood case, but it means that in our analysis, Conceptual scaffolding could not be distinguished from overall frequency of AI use. We could tentatively interpret this to mean that conceptual help (i.e. explanations, formulas, and brainstorming) forms the core of how often students decide to utilize AI for physics homework, with other AI uses building on this.

### 6.1.2 The Structures Emerged from the Data

The item groupings were not specified in advance. We used EFA on one sample to understand how students’ responses organized themselves, and the resulting three-factor structures held when tested when tested via CFA on a separate second sample. Moreover, the final models were refined on the second sample (one item was removed and a constraint was added to resolve a Heywood case), so the confirmation was not fully independent. We discuss this point further in the Limitations.

### 6.1.3 What the Removed Items Suggest

Three items tracking particular uses were removed from both scales: requesting clarification or rephrasing of the question (Item 5), checking correctness of the solution (Item 9), and generating similar practice problems (Item 12). It is possible that the removal of these items says something about the uses themselves. None of the three uses belongs clearly to one kind of help. Item 9, for instance, could be help to support a student’s reasoning if they use the check to identify and fix their own errors; however, it could also be used to replace their original solution if they accept the AI generated corrected solution. Item 5 could help get a student started down a correct solution path or it could be a way to have AI reframe a problem so that it is easier. So, the scales themselves provide insight about a behavior that may matter for learning. Development of items that separate supportive from substitutive checking would be a useful addition to future versions of this instrument.

## 6.2 How Students Use AI and Perceive AI Use

When students reported their AI use frequency using our FAI scale, the uses fell into three types. Conceptual Scaffolding (brainstorming, conceptual explanation, presentation of formulas, and explanation of final solutions) concerns help leave the reasoning with the student. This is similar to the idea of instrumental help discussed in the help-seeking literature (Gall, 1981; Karabenick & Berger, 2013). Explicit Guidance (step-by-step guidance and requesting complete solutions) covers help that supplies the path to the solution or the answer itself, which comes closer to offloading reasoning to the AI tool (Fan et al., 2025; Risko & Gilbert, 2016). Technical Tasks (math steps, alternative solution methods, and visualizations) concerns routine procedural work. Neither help-seeking nor cognitive offloading research conclusively states whether students should treat this kind of help as its own category, however the data suggests that they do. Surprisingly, receiving a hint grouped with Explicit Guidance as opposed to Conceptual Scaffolding. Hints are typically thought of as a way to point a student in the right direction when they are stuck on a problem. However, students may be asking for hints to get them started, or they may be coupling hints with step-by-step help in the same session. In other words, students who do one also do the other. It could also be the case that when using AI, a hint works differently than a hint from an instructor. When an instructor gives a student a hint, the instructor decides how much to reveal. On the other hand, an AI tool may reveal more information than a student intended, and given the fact that students tend to accept AI output without much scrutiny (Krupp et al., 2024), this may result in students seeing hints as being more closely aligned with Explicit Guidance than with benign Conceptual Scaffolding. More research is needed to conclusively support this interpretation.

Integrity perceptions grouped differently. AI uses that do the students’ work for them (i.e. requesting complete solution, step-by-step guidance, and help with math steps) formed the Substitution factor: the factor perceived as the most serious violation of academic integrity by both the US and Israeli samples. This is consistent with the idea of cognitive lift introduced by Mah et al. (2024) to delineate between learning and cheating when using AI. Cognitive lift is the idea that what matters most is who does the thinking. The other uses formed two factors that students perceive as less serious academic integrity violations. Low-Risk Conceptual Assistance (hints, brainstorming, conceptual explanation, and reminders of formulas) and Supplementary Assistance (explanation of final result, alternative solutions, and visualizations) each describe support and extras around a student’s own work as opposed to replacement for it. The formation of these two factors is consistent with evidence that students draw a line between acceptable and unacceptable uses of AI task by task as opposed to treating AI tools as being uniformly allowed or forbidden (R. Chen et al., 2026; Lee et al., 2024). Interestingly, help with technical mathematical steps grouped under Substitution along with complete solutions. When completing physics problems, students may see working through mathematics as part of doing the problem, which could then lead them to view asking AI to do math steps as handing over the work to AI. This interpretation is a hypothesis and would require further study to establish more definitively.

### 6.2.1 Structural Misalignment Between Use Frequency and Integrity Perceptions

Since both scales share the same items, we can ask whether students group AI uses the same way when they report frequency and when they report their integrity perceptions. For most items they do, however three uses group differently across the two scales (Table 2). Receiving a hint grouped with Explicit Guidance on the FAI scale, however, it grouped with Low-Risk Conceptual Assistance on the IAI scale. Help with technical mathematical steps had the opposite pattern: It grouped with Technical Tasks on the FAI scale, but grouped with Substitution on the IAI scale. Receiving an explanation grouped with Conceptual Scaffolding on the FAI scale and with Supplementary Assistance on the IAI scale (this was a shift between two forms of help that students regarded as relatively benign).

The first two shifts are interesting because students appear to use hints the way they use step-by-step guidance and complete solutions, while their perceptions of hints is no more serious than querying AI for a conceptual explanation. Technical mathematical help, on the other hand, groups with routine support (such as graphs and alternative solutions) in practice, but students report perceiving receiving technical mathematical help from AI as a serious violation of academic integrity. These are examples of places where students’ reported beliefs and their practices diverge, and this may be where clear guidance would be of most help. For instance, instructors who allow the use of AI for hints but not for complete solutions may need to explicitly state or scaffold what a hint from AI should look like. Instructors who permit AI use for mathematical steps may need to state this explicitly to students, since students themselves may be unsure of what is or is not an acceptable AI use.

The shifts discussed in this section were only visible because use and integrity ratings were collected on the same items. Had use and integrity perceptions been measured using different tasks, this comparison would not have been possible. This is why we decided to use the paired design argued for in Section 2.1.

Importantly, we note that factor groupings describe how responses to items vary together across students. They show that students who use hints also tend to use step-by-step help often, and that students who perceive using AI for hints as acceptable also tend to judge using AI to explain concepts as acceptable. This does not show that any individual student uses a form of help that they perceive to be a violation of academic integrity. Whether students’ integrity perceptions relate to their own use is its own question and which we investigate in a separate study currently under review (Ben-Zion et al., under-review) .

## 6.3 Measurement Invariance

Measurement invariance was not guaranteed. The two samples responded in different languages, studied in different academic systems, and may hold different norms regarding academic integrity. Cultural differences can affect even the way respondents answer a questionnaire. For example, a previous study comparing students in Canada and South Korea cautioned that some of the differences it found may reflect differences in response style, such as the tendency to choose the neutral option, rather than differences in the attitudes themselves (Harrington et al., 2025). Against this background, the finding that both scales were invariant at the scalar level is substantive. The distinctions by which students use AI and judge that use are therefore shared across the two settings. Accordingly, the country differences reported below reflect differences in level, not differences in the meaning of the items. This finding also establishes the validity of latent mean comparisons between Israel and the United States.

## 6.4 Country Differences

The two countries differed in opposite directions. Israeli students reported more frequent AI use on all three factors. The largest difference was in Explicit Guidance, the class of uses in which AI comes closest to producing the solution itself. In contrast, U.S. students judged all three classes of use as more serious violations of academic integrity. That is, the sample that judged AI use more strictly was also the sample that used it less.

Several features of the two settings may account for these differences, and the present data cannot separate them. First, the language of instruction differs. Israeli students study in Hebrew, which offers fewer written solutions and other learning resources. A tool that responds in any language may therefore be more useful to them. In physics, the decline in searches for core concepts after generative AI tools became available was smaller in English-speaking regions (Ben-Zion et al., 2026), although Israel was not included in that analysis. Second, the institutional contexts differ. Courses differ in how they address AI use, and institutions differ in how they communicate and enforce integrity rules. An earlier comparison of Israeli and American students found similar levels of self-reported dishonesty in the two countries but pointed to differences in willingness to report peers (Peled et al., 2019). Third, the composition of the samples differs. The U.S. students were mostly in their first year, whereas the Israeli students were older and further along in their studies (Table 1). Country is therefore confounded here with institution, an idea we discuss further in section 7 (Limitations).

# 7. Implications and Conclusion

## 7.1 Implications for Researchers

The two scales offer researchers a short, validated instrument that measures AI use for specific homework tasks, rather than only overall frequency of use. The same items are rated for both use frequency and for the seriousness of the integrity violation of each task. The instrument can therefore be used to study the relation between the norms the students value and the students’ behavior, including the cases in which the two do not match. The scales are available in English and Hebrew and were found to be invariant across the two countries, so they can be used cross-national comparisons between the US and Israel. They can also be adapted to other STEM fields, other languages, or other forms of assessment, provided that invariance is retested in each new setting. Because AI tools change rapidly, repeated administrations of the same instrument can show how patterns of use and judgment change over time against a stable, validated measure.

### 7.2 Implications for Instructors

For instructors, both scales are similarly relevant. It is of prime importance for instructors to understand student practices and perspectives. At minimum, this understanding will help educators to understand the extent to which their course practices and policies align with student practices, and to improve this alignment as necessary. Such understanding can also serve as a productive starting point for class discussion for educators who seek to clarify their own positions and policies proactively. AI usage is an area in which students are seeking guidance and have noted that formal policies–when they even exist– vary from class to class, often in contradictory fashion. In fact, the technology has emerged and evolved so rapidly that, unlike the case of age-old forms of academic misconduct like plagiarism, there is no particular reason to believe that faculty know the most widely-accepted and important set of norms and must merely impart them to students (Tsao, 2025). In many courses, it will be worth working with students to establish collectively agreed to norms, practices and policies. This instrument can provide an excellent starting point to such work.

### 7.3 Implications for Institutions

Meanwhile, at an institutional scale, such an instrument (translated and validated across disciplinary contexts) can serve multiple productive purposes. Having an institution-wide census on AI usage brings clarity to actual practice at the kind of fine-grained level which is necessary to track practices and perspectives over time, to understand disciplinary differences, and ultimately to establish overarching, relevant, and supportive structures and policies for students and educators alike. Professional development can be tailored to the support faculty in meeting the current needs of students, in light of their experiences and perspectives. For example, the institution might create learning communities linking departments where students report similar experiences (Perl-Nussbaum & Finkelstein, 2026). Ultimately, this approach allows for nuanced policies and practices at the institution that are focused on the lived experiences of students and educators in each domain.

## 8. Declaration of generative AI and AI-assisted technologies in the manuscript preparation process

During the preparation of this work the authors used Claude (Anthropic) in order to improve phrasing and language clarity. After using this tool, the authors reviewed and edited the content as needed and take full responsibility for the content of the published article.

## 9. Acknowledgements

The authors thank Moria Shamshian for assistance with calculating the descriptive statistics for this study.

# Figures

**Figure 1**

*Hierarchical Measurement Model for the Frequency of AI Use Scale*

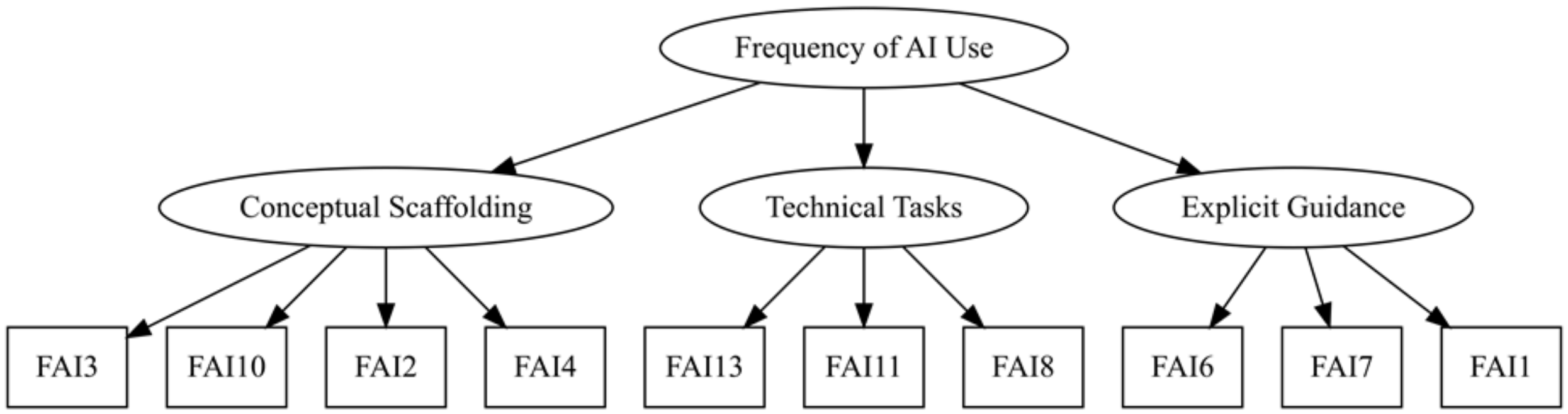

*Note.* Frequency of AI Use is the second-order latent construct. Ellipses denote latent variables and rectangles are observed indicators. FAI item numbers refer to the homework tasks listed in Table 2.

**Figure 2**

*Hierarchical Measurement Model for the Integrity Perceptions of AI Use Scale*

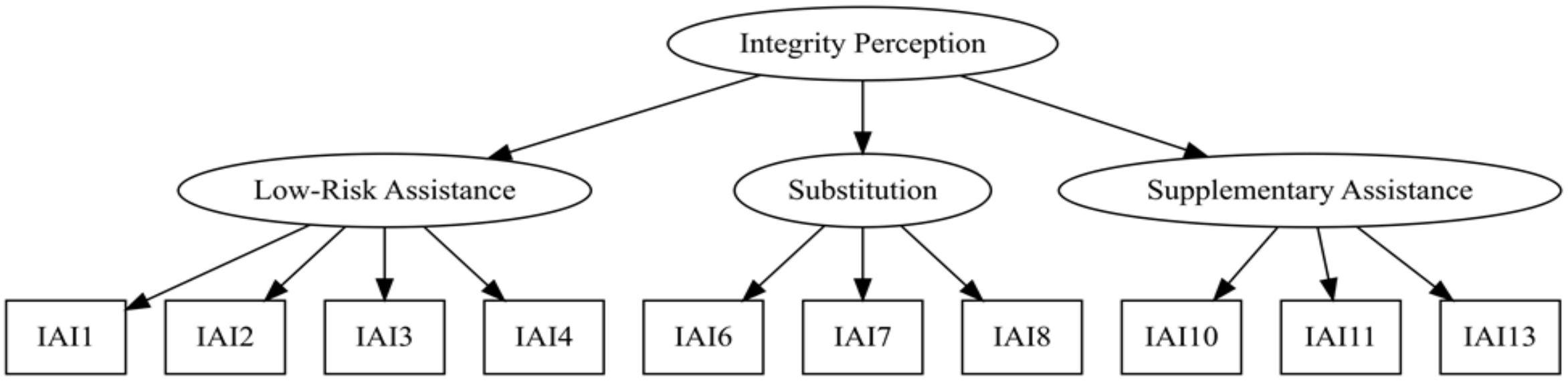

*Note.* Integrity Perception is the second-order latent construct. Circles denote latent variables and rectangles observed indicators. IAI item numbers refer to the homework tasks listed in Table 2.

**Figure 3**

*Standardized Solution for the Frequency of AI Use Scale*

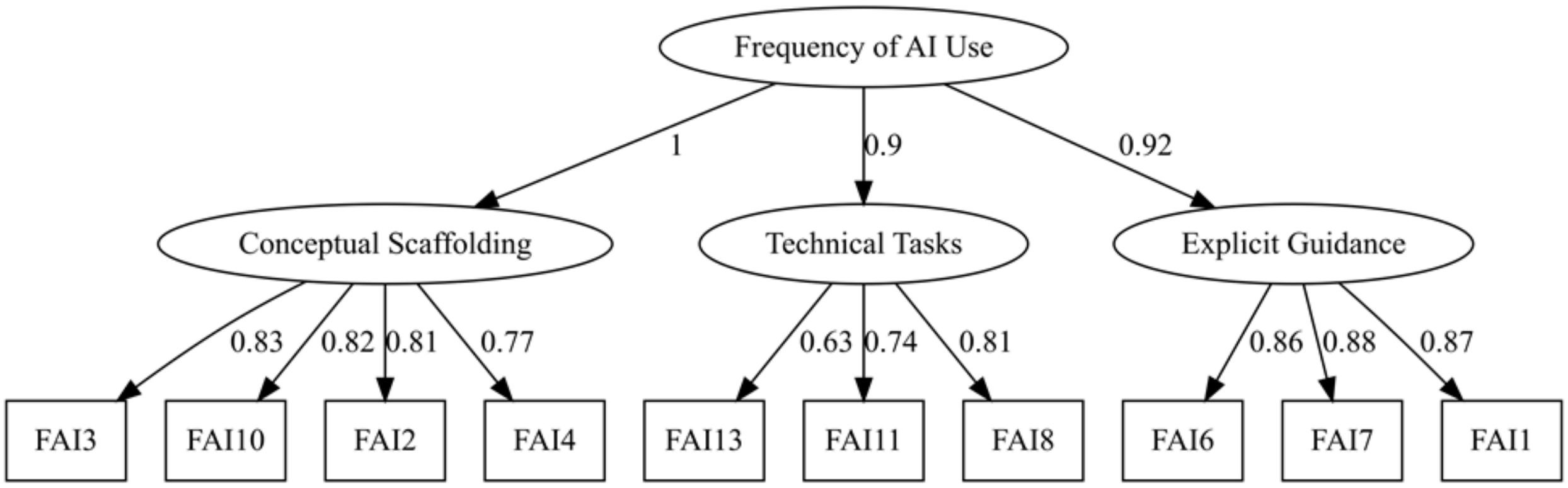

*Note.* Values on paths are standardized loadings; values on the short inward arrows are residual variances.

**Figure 4**

*Standardized Solution for the Integrity Perceptions of AI Use Scale*

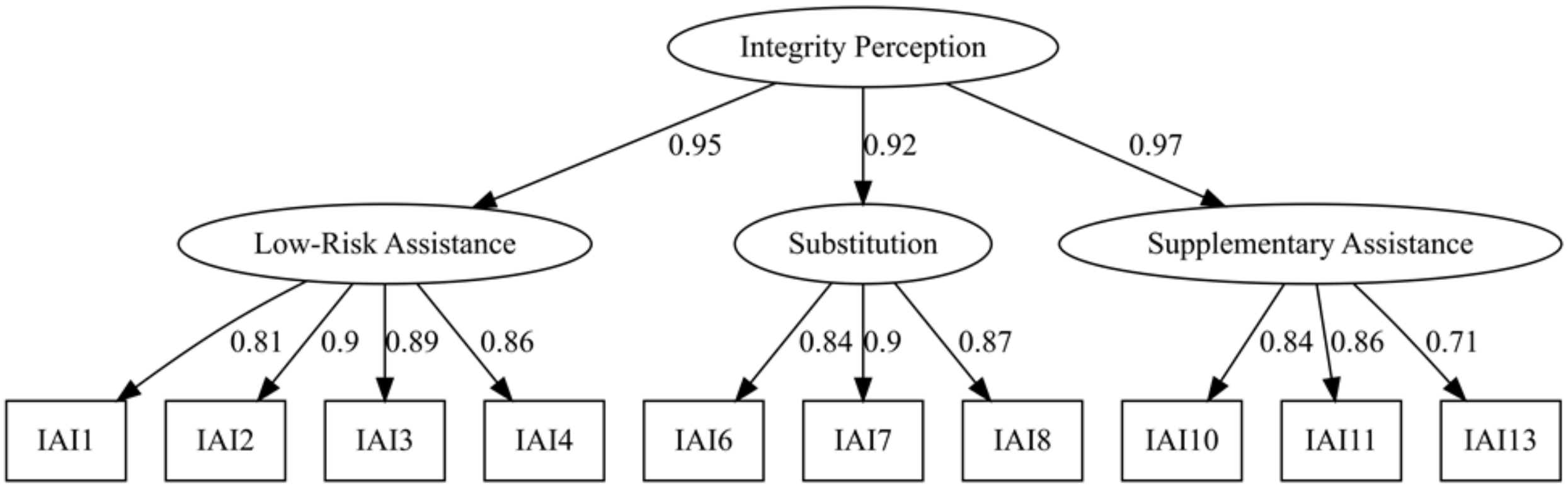

*Note.* Values on paths are standardized loadings; values on the short inward arrows are residual variances.

# Appendix A. Survey Instrument

The survey was administered online through Qualtrics in the language of instruction: English at the U.S. institution and Hebrew at the Israeli institution, with parallel item content. The English version is reproduced below. Items FAI1–FAI13 and IAI1–IAI13 refer to the same 13 AI uses.

## Part 1. Frequency of AI Use (FAI)

AI-based methods: When solving physics homework problems, how often do you use each of the following?

| Code | Item |
| --- | --- |
| FAI1 | Receiving a hint for the solution |
| FAI2 | Conducting brainstorming about the problem |
| FAI3 | Receiving explanations of physics concepts needed for the solution |
| FAI4 | Receiving reminders of relevant formulas |
| FAI5 | Requesting clarification or rephrasing of the question wording |
| FAI6 | Requesting a complete solution to the problem (pasting the full question) |
| FAI7 | Receiving step-by-step guidance throughout the solution |
| FAI8 | Receiving help with technical mathematical steps (calculations, integrals) |
| FAI9 | Checking correctness of the solution |
| FAI10 | Receiving an explanation of the final result |
| FAI11 | Requesting alternative solution methods |
| FAI12 | Generating similar practice problems |
| FAI13 | Creating graphs or visualizations for illustration |

*Response scale: 1 = Never, 2 = Rarely, 3 = Sometimes, 4 = Often, 5 = Almost always.*

## Part 2. Perceived Academic Integrity of AI Use (IAI)

AI-based methods: To what extent does each of the following constitute a violation of academic integrity when used for solving physics homework?

| Code | Item |
| --- | --- |
| IAI1 | Receiving a hint for the solution |
| IAI2 | Conducting brainstorming about the problem |
| IAI3 | Receiving explanations of physics concepts needed for the solution |
| IAI4 | Receiving reminders of relevant formulas |
| IAI5 | Requesting clarification or rephrasing of the question wording |
| IAI6 | Requesting a complete solution to the problem (pasting the full question) |
| IAI7 | Receiving step-by-step guidance throughout the solution |
| IAI8 | Receiving help with technical mathematical steps (calculations, integrals) |
| IAI9 | Checking correctness of the solution |
| IAI10 | Receiving an explanation of the final result |
| IAI11 | Requesting alternative solution methods |
| IAI12 | Generating similar practice problems |
| IAI13 | Creating graphs or visualizations for illustration |

*Response scale: 1 = Not a violation at all - Completely legitimate use; 2 = Minor violation - Small deviation from academic integrity; 3 = Moderate violation - Significant deviation from academic integrity; 4 = Serious violation - Serious breach of academic integrity; 5 = Very serious violation - Most severe breach of academic integrity.*

## Part 3. AI Errors

When using AI for physics problems, how often do you encounter ‘hallucinations’ (responses that look convincing but are factually or mathematically incorrect)?

*Response scale: 1 = Never (0%), 2 = Rarely (up to 25% of the time), 3 = Sometimes (26–50% of the time), 4 = Often (51–75% of the time), 5 = Almost always (76–100% of the time).*

## Part 4. Perceived AI Dependence

To what extent do you agree with the following statement: Using AI for homework assignments prevents me from developing deep independent thinking skills (serving as a ‘crutch’).

*Response scale: 1 = Strongly Disagree, 2 = Disagree, 3 = Neutral (Neither agree nor disagree), 4 = Agree, 5 = Strongly Agree.*

## Part 5. Demographic Information

Students also reported their department or major, year of study, GPA, gender, and age.